\documentclass[conference]{IEEEtran}
\usepackage{amsmath,graphicx}
\usepackage{newtxtext}
\usepackage{cite}
\usepackage{amssymb,amsfonts}
\usepackage{textcomp}
\usepackage{xcolor}
\usepackage{booktabs}
\usepackage{subcaption}
\usepackage{etoolbox}
\usepackage{url}

\title{TorchTomo: Differentiable Scan Geometry for CT Self-Calibration and Motion Recovery}

\author{
  \IEEEauthorblockN{
    Mehmet Ozan Unal$^{\star,\dagger}$,
    Hasan Ta\c{s}k{\i}n$^{\star,\dagger}$,
    Metin Ertas$^{\dagger}$, and
    Isa Yildirim$^{\star,\dagger}$
  }
  \IEEEauthorblockA{
    $^{\star}$Department of Electronics and Communication Engineering, $^{\dagger}$Biomedical Imaging and AI Laboratory (BIAI Lab)\\
    Istanbul Technical University, Istanbul, T\"{u}rkiye
  }
}

\begin{document}
\maketitle

\begin{abstract}
Computed tomography (CT) reconstruction assumes a known scan geometry, but a center-of-rotation offset or patient motion violates this assumption and produces double or blurred edges. Prior work derives geometry gradients through filtered backprojection (FBP) and through forward and back projection for cone-beam rigid motion. We combine geometry gradients through a forward projector, its exact discrete adjoint (transpose), backprojection and FBP operators for 2D CT. We present TorchTomo, a PyTorch library for parallel-, fan- and cone-beam CT in which the per-view angles, detector and source shifts and fan distances are trainable parameters of all four operators; we evaluate it in 2D. Therefore, a reconstruction's own data consistency becomes a ground-truth-free objective for calibration and motion estimation. A geometry gradient through TorchTomo's CUDA backprojection takes 4.15 ms at 512 px and 360 views, 30 to 60 times faster than an existing differentiable backprojector, and its projector and adjoint agree to a dot-test defect of about $10^{-10}$, against about $10^{-4}$ for widely used toolboxes. On measured scans of six objects, center-of-rotation calibration follows known detector shifts within 0.031 bins and is as accurate as a fine grid search while running 2.5 to 3.5 times faster. In simulated motion, jointly fitting per-view shifts and angles roughly halves the angle error, from $0.303^\circ$ to $0.162^\circ$ (Holm-corrected $p=6.4\times10^{-4}$). TorchTomo is open source at \url{https://github.com/itu-biai/torchtomo}.
\end{abstract}


\section{Introduction}
\label{sec:intro}

Computed tomography (CT) reconstruction assumes that the scan geometry is known exactly: the angle of each view, the detector offset, and the source and detector distances~\cite{kak2001principles}. Analytical filtered backprojection (FBP) and iterative methods inherit this assumption from their operators~\cite{vanaarle2016astra,kim2023leap}. In practice, a center-of-rotation offset or patient motion during the scan makes the measured sinogram inconsistent with the assumed geometry, and even small errors produce double edges (tuning-fork artifacts) and blur fine structure (Fig.~\ref{fig:calibration}).

Automatic differentiation has made CT operators part of deep learning pipelines, and several libraries differentiate their projectors with respect to the image and the sinogram~\cite{ronchetti2020torchradon,jiang2025ctorch,sun2026diffct}. Gradients with respect to geometry itself are more recent. Thies et al.\ derived the Jacobian of fan-beam backprojection with respect to each view's projection matrix and used it for motion compensation with a learned autofocus loss~\cite{thies2023gradient}, and later extended it to cone-beam head CT~\cite{thies2025gradient}. Jiang et al.\ differentiated cone-beam forward and back projection with respect to rigid motion~\cite{jiang2026differentiable}.

\begin{figure}[t]
    \centering
    \includegraphics[width=\linewidth]{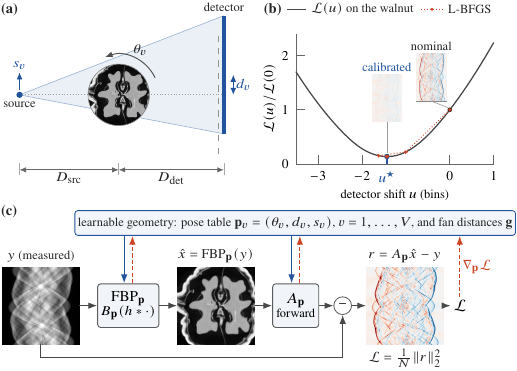}
    \caption{\textit{Scan geometry is a parameter of every operator, so a reconstruction's own data consistency can be minimized over it. (a) Learnable per-view pose $\mathbf{p}_v=(\theta_v,d_v,s_v)$ and fan distances $\mathbf{g}$; dashed line: nominal detector. (b) On the measured walnut scan (1200 views), the loss over a shared detector shift $u$ is smooth, with its minimum at $u^\star=-1.43$ bins, which L-BFGS (quasi-Newton) reaches in a few steps; the residual loses its edge structure there. (c) The pose table drives every operator (blue) and receives analytic gradients (red, dashed). Residuals share one color scale.}}
    \label{fig:overview}
\end{figure}

These gradients cover only part of the operator set: Thies et al.\ derive them through voxel-driven backprojection and FBP~\cite{thies2023gradient,thies2025gradient}, while Jiang et al.\ address cone-beam rigid motion, including geometric calibration~\cite{jiang2026differentiable}. LEAP, CTorch and diffct provide differentiable projector pairs~\cite{kim2023leap,jiang2025ctorch,sun2026diffct}; their cited descriptions differentiate image and sinogram variables rather than geometry parameters. Moreover, estimating the geometry from the data themselves is long established: data-consistency conditions~\cite{yu2007data,clackdoyle2015data} and epipolar consistency~\cite{aichert2015epipolar} for calibration and motion, image-based autofocus for the center of rotation~\cite{donath2006automated,kingston2011reliable}, and gradient descent on total variation~\cite{cheng2018correction} or on an automatic-differentiation forward model~\cite{du2021adorym}. Our objective belongs to this family. We add two things: its gradient over every view's pose costs only milliseconds, and we compare it on measured scans with grid search, Vo's method~\cite{vo2014reliable,vo2021data}, phase correlation~\cite{argyriou2003estimation} and projection matching~\cite{gursoy2017rapid}.

We present TorchTomo, our open-source CUDA operator library for PyTorch, in which the per-view angles, detector and source shifts and the fan distances are trainable parameters of four operators: the forward projector $A$, its exact adjoint (transpose) $A^{\top}$, the backprojection used inside FBP, and FBP itself (Fig.~\ref{fig:overview}). Because a geometry gradient costs milliseconds, the data consistency of a reconstruction becomes a ground-truth-free objective that the limited-memory quasi-Newton method L-BFGS~\cite{liu1989limited} can minimize over a center-of-rotation offset or over every view's pose. Our contributions are:
\begin{enumerate}
    \item Geometry gradients through the forward projector, its exact adjoint, the backprojection and FBP for parallel- and fan-beam CT on CUDA kernels, 30 to 60 times faster than the backprojection gradient of Thies et al., on a forward and adjoint pair matched to rounding error.
    \item Ground-truth-free center-of-rotation calibration that follows known shifts on measured scans to a few hundredths of a bin and is as accurate as a fine grid search while running 2.5 to 3.5 times faster.
    \item Joint per-view shift and angle estimation that roughly halves the angle error at a PSNR within 0.04 dB of the true geometry.
\end{enumerate}

\section{Method}
\label{sec:method}

\subsection{Operators and scan geometry}

We treat the 2D scan geometry as a set of parameters rather than as fixed operator settings. In parallel beam, view $v=1,\ldots,V$ has the pose $\mathbf{p}_v=(\theta_v,d_v)$, which places the source and detector for that view: its angle $\theta_v$ (rad) and its lateral detector shift $d_v$ (bins). In fan beam, the pose adds the lateral source shift $s_v$, so $\mathbf{p}_v=(\theta_v,d_v,s_v)$, and the view-independent parameters $\mathbf{g}=(D_{\mathrm{src}},D_{\mathrm{det}},w_{\mathrm{det}})$ are the source distance, the detector distance and the detector spacing. We write $\mathbf{p}$ for the pose table together with $\mathbf{g}$.

For a geometry $\mathbf{p}$, $A_{\mathbf{p}}$ is the forward projector, $A_{\mathbf{p}}^{\top}$ its exact discrete adjoint and $B_{\mathbf{p}}$ the backprojection used in FBP, $\mathrm{FBP}_{\mathbf{p}}(y)=B_{\mathbf{p}}(h*y)$, where $y$ is the sinogram and $h$ the Ram-Lak filter~\cite{kak2001principles}. $A_{\mathbf{p}}^{\top}$ and $B_{\mathbf{p}}$ are different operators: the first is the transpose that iterative and unrolled methods need~\cite{zeng2000unmatched}, the second the backprojection that makes FBP accurate. We measure how close a pair is to a transpose with the dot test over random image ($x$) and sinogram ($y$) pairs,
\begin{equation}
\epsilon_{\mathrm{adj}} = \operatorname*{median}_{(x,y)} \frac{\lvert \langle A x, y \rangle - \langle x, A^{\top} y \rangle \rvert}{\lVert A x \rVert \lVert y \rVert + \lVert x \rVert \lVert A^{\top} y \rVert}.
\label{eq:dot}
\end{equation}

\subsection{Geometry gradients}

Gradients with respect to every entry of $\mathbf{p}_v$ and $\mathbf{g}$ flow through all four operators, so any loss built from $A_{\mathbf{p}}$, $A_{\mathbf{p}}^{\top}$, $B_{\mathbf{p}}$ or $\mathrm{FBP}_{\mathbf{p}}$ can be minimized over the geometry by the chain rule. Each operator is a PyTorch \texttt{autograd.Function} whose forward and backward passes, including the first-order analytic derivatives with respect to the geometry, run as CUDA kernels on the input tensors without copies. A pure PyTorch implementation of the same operators, the PyTorch path, runs in float64, supports higher-order derivatives and serves as the reference for the CUDA gradients. Because the operators interpolate linearly, their derivative with respect to a position is one-sided at pixel and bin centers.

\subsection{Self-calibration objective}

When the true image is unknown, we estimate geometry parameters $u$ by minimizing the data consistency of the reconstruction in sinogram space,
\begin{equation}
\mathcal{L}(u) = \frac{1}{N} \big\lVert A_u \, \mathrm{FBP}_u(y) - y \big\rVert_2^2,
\label{eq:loss}
\end{equation}
where $y$ is the measured sinogram with $N$ entries and $A_u$ and $\mathrm{FBP}_u$ use the geometry that $u$ drives. For center-of-rotation calibration, $u$ is one shift shared by all views: either the detector shift (detector model) or the source and detector shifted together (axis model). For per-view motion, $u$ is the shift $d_v$, or the shift and angle $(d_v,\theta_v)$, of every view. We minimize $\mathcal{L}$ with L-BFGS~\cite{liu1989limited}.

With a free shift for every view, $\mathcal{L}$ has many local minima, especially when the motion contains fast view-to-view jitter. We therefore optimize coarse to fine: the sinogram is blurred along the detector by Gaussian kernels with $\sigma=4$, 2, 1 and 0 bins, L-BFGS runs for up to 60 iterations at each level, and each level starts from the previous estimate. Data consistency does not change under a rigid motion of the object: a translation $(t_x,t_y)$ shifts view $v$ by $t_x\cos\theta_v+t_y\sin\theta_v$, and a rotation offsets all angles equally. Before scoring, we therefore remove from the shift error $\mathbf{e}=\hat{\mathbf{d}}-\mathbf{d}$ (estimated minus true shifts $d_v$) its projection $P\mathbf{e}$ onto $\mathrm{span}\{\cos\theta_v,\sin\theta_v\}$, giving $\mathrm{RMSE}_d=V^{-1/2}\lVert(I-P)\mathbf{e}\rVert_2$. $\mathrm{RMSE}_\theta$ is the RMS of the angle error $\hat{\theta}_v-\theta_v$ after removing its mean.

\section{Experiments and Results}
\label{sec:experiments}

\begin{table}[t]
  \centering
  \caption{\textit{The operators underneath are exact and competitive, and geometry gradients through them cost a few milliseconds.}}
  \label{tab:operators}
  \footnotesize
  \setlength{\tabcolsep}{4pt}
  \begin{subtable}{\columnwidth}
    \centering
    \caption{\textit{Fixed geometry (512 px, 360 views, batch 4): time per call including each library's adapter (Fwd: forward projection; BP: backprojection, for TorchTomo its exact adjoint $A^{\top}$), Shepp-Logan PSNR of each library's own projector and ramp FBP, and adjoint defect $\epsilon_{\mathrm{adj}}$ of Eq.~\eqref{eq:dot}, median of 100 pairs (float32 operators, float64 inner products).}}
    \label{tab:operators-fixed}
    \begin{tabular}{@{}lccccc@{}}
\toprule
 & \multicolumn{3}{c}{Time (ms)} & PSNR & \\
\cmidrule(lr){2-4}
Library & Fwd & BP & FBP & (dB) & $\epsilon_{\mathrm{adj}}$ \\
\midrule
\multicolumn{6}{@{}l}{\textit{Parallel beam}} \\
TorchTomo CUDA & 2.20 & 1.96 & 0.64 & 30.08 & $4\times10^{-10}$ \\
LEAP & 2.62 & 1.63 & 7.60 & 30.35 & not measured \\
torch-radon & 0.67 & 0.63 & 0.88 & 30.08 & $5\times10^{-5}$ \\
ASTRA & 2.94 & 3.42 & 6.96 & 30.37 & $1\times10^{-4}$ \\
\midrule
\multicolumn{6}{@{}l}{\textit{Fan beam}} \\
TorchTomo CUDA & 2.72 & 2.98 & 1.10 & 29.38 & $3\times10^{-10}$ \\
LEAP & 4.89 & 3.52 & 17.78 & 29.61 & not measured \\
torch-radon & 1.42 & 0.80 & 1.29 & 29.26 & $1\times10^{-4}$ \\
ASTRA & 3.87 & 12.37 & 16.04 & 29.51 & $1\times10^{-4}$ \\
\bottomrule
\end{tabular}

  \end{subtable}

  \vspace{4pt}

  \begin{subtable}{\columnwidth}
    \centering
    \caption{\textit{Geometry-gradient cost in ms (fan beam, batch 1): one operator call plus the gradient with respect to a per-view shift, median of 3 sessions; every session range is within 3.5\% of the median except the CUDA Fwd and Adj (adjoint) at 256 px, up to 13\%. Peak memory is from the PyTorch allocator, so it is not reported for the numba kernels of Thies et al.~\cite{thies2023gradient}. The two implementations parameterize the shift differently (projection-matrix translation against a pose column).}}
    \label{tab:operators-gradient}
    \begin{tabular}{@{}lccccc@{}}
\toprule
 & Thies & \multicolumn{4}{c}{TorchTomo} \\
\cmidrule(lr){2-2}\cmidrule(l){3-6}
 & & PyTorch & \multicolumn{3}{c}{CUDA} \\
\cmidrule(lr){3-3}\cmidrule(l){4-6}
Size, views & BP & BP & BP & Fwd & Adj \\
\midrule
256, 360 & 63.87 & 91.72 & 2.12 & 4.87 & 5.02 \\
512, 360 & 250.98 & 361.84 & 4.15 & 6.37 & 7.86 \\
512, 720 & 277.65 & OOM & 7.44 & 10.46 & 13.79 \\
\midrule
Peak MiB, 512, 360 & n/a & 9020 & 24 & 76 & 76 \\
\bottomrule
\end{tabular}

  \end{subtable}
\end{table}

\begin{table}[t]
  \centering
  \caption{\textit{Data-consistency gradients follow known center-of-rotation shifts on measured scans to a few hundredths of a bin. Absolute injection error in bins, median and worst over 4 known shifts per scan, and time per scan; detector model; walnut with 1200 and 120 views. Vo's method and phase correlation assume parallel-beam projections, which these fan-beam scans are not. Gradient against grid: Holm $p=0.97$; against Vo's method and phase correlation: Holm $p=2.2\times10^{-8}$ (28 paired injections).}}
  \label{tab:cor}
  \footnotesize
  \setlength{\tabcolsep}{3pt}
  \begin{tabular}{@{}llccc@{}}
\toprule
Scans & Method & Median & Worst & Time (s) \\
\midrule
HTC 2022 (5) & gradient (ours) & 0.004 & 0.013 & 0.22 \\
 & grid & 0.000 & 0.020 & 0.56 \\
 & Vo's method & 0.100 & 0.200 & 0.56 \\
 & phase correlation & 0.095 & 44.149 & 0.00 \\
\midrule
walnut, 1200 & gradient (ours) & 0.007 & 0.014 & 0.31 \\
 & grid & 0.010 & 0.020 & 0.85 \\
 & Vo's method & 0.125 & 0.200 & 0.81 \\
 & phase correlation & 31.731 & 84.727 & 0.00 \\
\midrule
walnut, 120 & gradient (ours) & 0.024 & 0.031 & 0.12 \\
 & grid & 0.040 & 0.040 & 0.41 \\
 & Vo's method & 0.125 & 0.200 & 0.14 \\
 & phase correlation & 82.138 & 212.929 & 0.00 \\
\bottomrule
\end{tabular}

\end{table}

\textbf{Setup.} All runs used one RTX 2080 Ti (11 GB), TorchTomo v0.5.0, Python 3.10.12, PyTorch 2.4.0 and CUDA 12.1; scripts and results are at \url{https://github.com/itu-biai/torchtomo-benchmark}. Table~\ref{tab:operators-fixed} compares the operators with LEAP 1.26~\cite{kim2023leap}, torch-radon 1.0.0~\cite{ronchetti2020torchradon} and ASTRA 2.5.0~\cite{vanaarle2016astra} on the Shepp-Logan phantom.

For calibration we use seven measured fan-beam scans of six objects: the five HTC 2022 scans (solid disc, ta, tb, tc, td; 721 views)~\cite{meaney2023helsinki} and the FIPS walnut at 1200 views and subsampled to 120 views~\cite{hamalainen2015walnut}. Their true center of rotation is unknown, so we shift each sinogram by a known $\delta \in \{-5.3, -2.6, 2.6, 5.3\}$ bins and score $e(\delta) = (\hat{u}(y_{\delta}) - \hat{u}(y)) - \delta$, which gives 28 paired cases; this tests whether an estimate follows a known shift, not its absolute accuracy. The baselines are a grid search on the same loss (1 bin steps over $\pm12$ bins, then 0.02 bin steps), Vo's method~\cite{vo2014reliable,vo2021data} on the first half turn with a 0.25 bin search step, and phase correlation~\cite{argyriou2003estimation}. For motion, the Shepp-Logan phantom and the organizers' reconstructions of the five HTC 2022 scans (256 px, 256 parallel views over $[0,\pi)$, one detector bin per pixel, 1\% Gaussian noise, seeds 0, 1 and 2) give 18 cases per scenario. The first scenario applies a slow drift of up to 4 px plus 0.5 px jitter, and the second adds about $0.3^\circ$ of angle jitter; the baseline is projection matching~\cite{gursoy2017rapid}. We compare the gradient method with each baseline by the paired Wilcoxon signed-rank test, Holm-corrected within each experiment, and report the rank-biserial $r$; cases that share an object are not independent, so the $p$-values are indicative.

\textbf{Operators and gradient cost.} Among the four libraries, TorchTomo has the fastest FBP at 360 views in both geometries (Table~\ref{tab:operators-fixed}): 0.64 ms in parallel beam, 11.9, 10.9 and 1.38 times faster than LEAP, ASTRA and torch-radon, and 1.10 ms in fan beam, 16.2, 14.6 and 1.17 times faster. torch-radon is faster for forward projection and backprojection because it interpolates with the GPU's fast but inexact texture units. The Shepp-Logan PSNR of ramp FBP is within 0.3 dB of the others. TorchTomo's exact pair has an adjoint defect of about $10^{-10}$, matched to rounding error, against about $10^{-4}$ for ASTRA, torch-radon and TorchTomo's approximate backprojection.

At 512 px and 360 views, a geometry gradient through the CUDA backprojection takes 4.15 ms (Table~\ref{tab:operators-gradient}), against 250.98 ms for the backprojector of Thies et al.\ and 361.84 ms and 9020 MiB for the PyTorch path. The speed-up over Thies et al.\ is about 30, 60 and 37 times at the three sizes; doubling the views raises their time only 1.1 times against 1.8 times for TorchTomo, so part of the gap is a fixed per-call cost. Forward and adjoint geometry gradients, which Thies et al.\ do not provide, take 6.37 and 7.86 ms. The float32 CUDA gradients are as accurate as the float32 PyTorch path, within a factor of about 2. Both differ from float64 by $10^{-5}$ to $10^{-2}$ depending on size and seed, the signature of the one-sided interpolation derivatives, while the outputs agree to about $2\times10^{-7}$.

\begin{figure}[t]
    \centering
    \includegraphics[width=\linewidth]{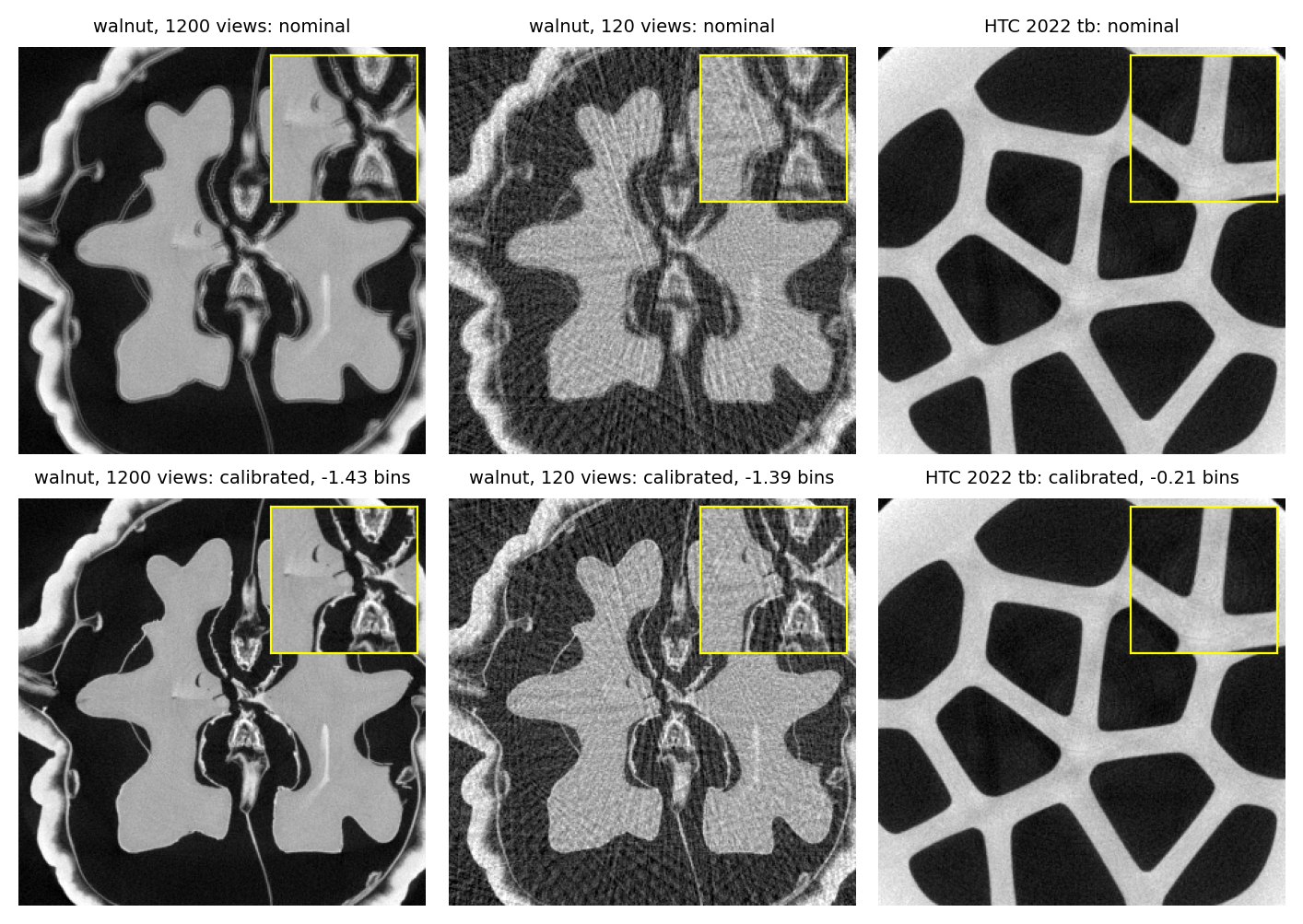}
    \caption{\textit{A detector offset doubles every edge of the walnut; gradient calibration removes it even from 120 views and leaves a centered scan unchanged. Top row: nominal geometry; bottom row: calibrated FBP (512 px, shared gray window). Yellow insets enlarge the center of each image.}}
    \label{fig:calibration}
\end{figure}

\begin{figure}[t]
    \centering
    \includegraphics[width=\linewidth]{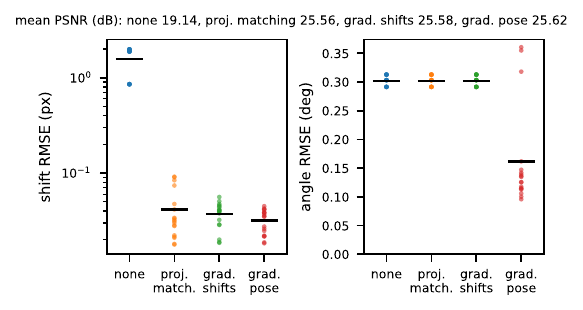}
    \caption{\textit{Fitting angles with shifts reduces the angle error at equal reconstruction quality; projection matching estimates shifts only. Shifts-and-angles scenario, 18 cases: dots are cases, bars are means; mean PSNR above the panels. The three high points in the angle panel are the rotationally symmetric HTC solid disc, whose angles are not identifiable.}}
    \label{fig:motion}
\end{figure}

\textbf{Center of rotation.} The gradient estimate agrees with the 0.02 bin grid search to a median paired difference of $-0.001$ bins (Table~\ref{tab:cor}; Holm $p=0.97$, $r=-0.01$) while running 2.5 to 3.5 times faster (0.12 to 0.31 s against 0.41 to 0.85 s per scan); the injected shifts are multiples of the grid step, which favors the grid. Vo's method is limited by its 0.25 bin search step (worst 0.200 against 0.031 bins, Holm $p=2.2\times10^{-8}$), and phase correlation, which pairs the $0^\circ$ and $180^\circ$ views that fan beam does not mirror, fails by tens of bins. The detector and axis estimates differ by the magnification (2.76 against 2.73 for the walnut, 1.35 against 1.35 for HTC tb). With the nominal geometry, the walnut's $-1.43$ bin detector offset doubles every edge; after calibration from 1200 or 120 views the edges are single, while the already centered HTC scan is unchanged (Fig.~\ref{fig:calibration}).

\textbf{Per-view motion.} In the shifts-and-angles scenario, fitting angles with the shifts reduces the angle RMSE from $0.303^\circ$ to $0.162^\circ$ (Fig.~\ref{fig:motion}; Holm $p=6.4\times10^{-4}$, $r=0.93$), which projection matching cannot change because it does not model angles. It also gives a slightly lower shift RMSE than fitting shifts alone (0.032 against 0.037 px, Holm $p=0.019$). Shift RMSE and PSNR do not differ significantly from projection matching (0.032 against 0.041 px and 25.62 against 25.56 dB, Holm $p=1.00$), and the PSNR is within 0.04 dB of reconstruction with the true geometry (25.66 dB); projection matching is about four times faster (0.18 against 0.70 s). In the shifts-only scenario, the two methods do not differ on any metric (Holm $p=1.00$), and both are within 0.05 dB of the true-geometry PSNR (25.83 dB).

\textbf{Failure cases.} In 3 of 18 cases, the HTC 2022 solid disc at each seed, the angle RMSE grew above the uncorrected value: a rotationally symmetric object carries no angle information.

\section{Conclusion}
\label{sec:conclusion}

We presented TorchTomo, an open-source PyTorch library for parallel-, fan- and cone-beam CT in which the scan geometry is a trainable parameter of every operator. A geometry gradient costs milliseconds, which turns calibration and motion estimation into minimizing the reconstruction's own data consistency. Without a calibration phantom, this matches a fine grid search for the center of rotation at about three times the speed and recovers per-view angles that projection matching does not model. TorchTomo also supports 3D cone-beam calibration, fan-distance and source-shift fitting, and joint reconstruction and geometry learning, left to future work. The motion experiments are synthetic and simulated with the fitting projector, and per-view motion needs a coarse-to-fine schedule.

\section{Compliance with Ethical Standards}
\label{sec:ethics}

This study used only numerical phantoms and the open-access HTC 2022~\cite{meaney2023helsinki} and FIPS walnut~\cite{hamalainen2015walnut} scans, so ethical approval was not required.

\section{Acknowledgments}
\label{sec:acknowledgments}

No funding was received for conducting this study.

\apptocmd{\thebibliography}{\setlength{\itemsep}{0pt}}{}{}
\bibliographystyle{IEEEtran}
\bibliography{index}

\end{document}